\documentclass{aastex631}
\usepackage{CJK}
\usepackage{multirow}
\usepackage{makecell}
\usepackage{graphicx}
\usepackage{rotating}
\usepackage{float}

\begin{document}
\begin{CJK*}{UTF8}{gbsn}
\title{Orbital Properties of PSR~J2032$+$4127 and PSR~J2108$+$4516 Revealed by Gaia DR4}

\shorttitle{Orbital Properties of Binary Pulsars}
\shortauthors{Shen et al.}

\author{Xianjin Shen}
\affiliation{Purple Mountain Observatory, Chinese Academy of Sciences, Nanjing 210023, People’s Republic of China}
\affiliation{School of Astronomy and Space Science, University of Science and Technology of China, Hefei 230026, People's Republic of China}

\author{Ying-Jie Li}
\affiliation{Purple Mountain Observatory, Chinese Academy of Sciences, Nanjing 210023, People’s Republic of China}
\affiliation{State Key Laboratory of Radio Astronomy and Technology, Purple Mountain Observatory, Chinese Academy of Sciences, 10 Yuanhua Road, Nanjing 210023, China}
\affiliation{School of Astronomy and Space Science, University of Science and Technology of China, Hefei 230026, People's Republic of China}

\author{Zehao Lin}
\affiliation{Purple Mountain Observatory, Chinese Academy of Sciences, Nanjing 210023, People’s Republic of China}

\author{Ye Xu}
\affiliation{Purple Mountain Observatory, Chinese Academy of Sciences, Nanjing 210023, People’s Republic of China}
\affiliation{State Key Laboratory of Radio Astronomy and Technology, Purple Mountain Observatory, Chinese Academy of Sciences, 10 Yuanhua Road, Nanjing 210023, China}
\affiliation{School of Astronomy and Space Science, University of Science and Technology of China, Hefei 230026, People's Republic of China}
\affiliation{Xinjiang Astronomical Observatory, Chinese Academy of Sciences, Urumqi, Xinjiang, 830011, People's Republic of China}

\author{Dejian Liu}
\affiliation{College of Mathematics and Physics, China Three Gorges University, Yichang 443000, People's Republic of China}
\affiliation{Center for Astronomy and Space Sciences, China Three Gorges University, Yichang 443000, People's Republic of China}

\author{Yan Sun}
\affiliation{Purple Mountain Observatory, Chinese Academy of Sciences, Nanjing 210023, People’s Republic of China}
\affiliation{State Key Laboratory of Radio Astronomy and Technology, Purple Mountain Observatory, Chinese Academy of Sciences, 10 Yuanhua Road, Nanjing 210023, China}
\affiliation{School of Astronomy and Space Science, University of Science and Technology of China, Hefei 230026, People's Republic of China}
\author{Jingjing Li}
\affiliation{Purple Mountain Observatory, Chinese Academy of Sciences, Nanjing 210023, People’s Republic of China}
\affiliation{State Key Laboratory of Radio Astronomy and Technology, Purple Mountain Observatory, Chinese Academy of Sciences, 10 Yuanhua Road, Nanjing 210023, China}
\affiliation{School of Astronomy and Space Science, University of Science and Technology of China, Hefei 230026, People's Republic of China}

\author{Kangteng Chang}
\affiliation{College of Mathematics and Physics, China Three Gorges University, Yichang 443000, People's Republic of China}
\affiliation{Center for Astronomy and Space Sciences, China Three Gorges University, Yichang 443000, People's Republic of China}
\author{Yao Huang*}
\affiliation{College of Mathematics and Physics, China Three Gorges University, Yichang 443000, People's Republic of China}
\affiliation{Center for Astronomy and Space Sciences, China Three Gorges University, Yichang 443000, People's Republic of China}

\correspondingauthor{Yao Huang}
\email{huangyao@ctgu.edu.cn}

\begin{abstract}

Gaia astrometry has proven to be a powerful tool for detecting dark companions in binary systems, but it has not yet been used to determine the orbital properties of pulsar binaries independently. We select 533 pulsars with available astrometric information from the ATNF Pulsar Catalogue and successfully cross-match 61 of them with Gaia DR4 sources. By fitting a 12-parameter Keplerian model to their astrometric data, we identify significant orbital signals in three pulsar binary systems, including one previously known system (i.e., PSR J1302-6350). This is the first direct detection of orbital motion in pulsar binaries through optical astrometry. By combining the mass functions derived from radio and $\gamma$-ray timing with those obtained from Gaia astrometry, we constrain the individual masses of the pulsars and their companions in the two newly identified systems. We obtain $M_p/M_{\rm c}\simeq2.0/13.6\,M_\odot$ for PSR~J2032$+$4127 and $2.5/16.1\,M_\odot$ for PSR~J2108$+$4516.

\end{abstract}


\section{Introduction}
\label{sec:introduction}

Neutron stars are the compact remnants left by massive stars at the end of their evolution \citep{bz34,t39,ov39}. Despite being among the dense objects known, their internal composition and equation of state remain poorly understood \citep{of16}. They manifest observationally as different classes of objects, including radio pulsars and magnetars \citep{h13,kb17}. Radio pulsars, in particular, are neutron stars whose rotating magnetospheric emission beams sweep across our line of sight, producing periodic radio pulses \citep{p68,g68}.

Since the discovery of the first pulsar \citep{hbp+68}, the ATNF pulsar catalogue (v2.9.0; \citealt{mht+05}) has grown to more than 4500 pulsars. Among them, binary pulsars are important targets for studying binary evolution, because their orbital periods, eccentricities, and companion masses/types all carry information about the formation of the neutron star and its subsequent evolution. Several hundred systems with measured orbital parameters are now known, beginning with the first binary pulsar \citep{ht75}. For some systems, the nature of the companion has been firmly established, providing important constraints on common-envelope evolution, mass transfer, and binary survival following supernova explosions \citep{l08,tkf+17}.

Known pulsar binaries have so far been found mainly through radio and X-ray observations. Radio timing measures the binary orbit from the deviations of the pulse arrival times from a spin model, and its accuracy depends on the detectability of the pulses, the length of the observing baseline, the timing
precision, and the orbital parameters themselves \citep[e.g.,][]{lk04,dcl+16}.
For neutron star binaries with ongoing accretion, X-ray observations can identify systems through the radiation produced as the neutron star accretes from its companion \citep[e.g.,][]{tv23,anz+23,nad+23}. Both approaches rely
on the radiation of the neutron star itself and are therefore limited by the corresponding observing conditions. A complementary approach proceeds from the optical companion, i.e. the identification of a stellar source positionally coincident with with a known pulsar, followed by the characterisation of its binary properties.

Along this route, early searches for optical counterparts relied mainly on cross-matching with multi-band catalogues \citep[e.g.,][]{mcp+14,jkc+18,a21}. A photometric position match alone, however, cannot establish that the optical source and the pulsar form a gravitationally bound system, nor can it provide
orbital parameters. To overcome this limitation, earlier optical spectroscopy attempted to identify pulsar binaries through radial-velocity measurements of the companion \citep{bbs+95}. For a few optically bright redback and black
widow systems, joint modelling of light curves and multi-epoch radial velocities has measured the orbital parameters and further constrained the companion and neutron star masses \citep{bkb+16,kbc+22,ktb+26}. These results show that the dynamics of the optical companion can independently test the binary orbit and constrain the mass of the compact object, but they still rely on high signal-to-noise spectroscopy and photometric monitoring, and so far apply only to a few spider pulsar systems.

Gaia DR3 \citep{gdr3+23a} released the first large set of astrometric binary orbit solutions \citep{gdr3+23b}, providing a new basis for searching for unseen compact objects through the orbital motion of visible companions. Such data have been used, together with stellar parameters, to select wide binaries
with potential compact companions \citep{atf22,sbm+23}. Follow-up work has combined multi-epoch radial velocities with astrometry in joint orbital analyses, both to test the reliability of the orbits and to constrain the companion masses \citep[e.g.,][]{esr+24,erl+24,lch+26,lsl+26}.
Some candidates have dynamical masses consistent with a neutron star, yet X-ray observations of a subset show no significant detections \citep[e.g.,][]{scm+24}, and radio pulsation searches have also found no significant signals \citep[e.g.,][]{zwx+26}. Although Gaia astrometric orbits have revealed numerous compact-companion candidates, no such astrometric orbital solutions have yet been reported for neutron star binaries already identified as radio pulsars.

Fortunately, the recently released Gaia DR4 \citep{GDR4+26} provides per-transit astrometry \citep{AGIS+26}, opening a new avenue for fitting astrometric binary orbits from multi-epoch data. In parallel, the number of pulsars with precise timing positions \citep[e.g.,][]{aaa+23,zrk+23,lch+26p,msb+23},
long-term binary timing \citep[e.g.,][]{jml+94,wjm04,lsk+15,hnl+17,afm+23,why+25,lwl+26},
and independent trigonometric parallax measurements \citep[e.g.,][]{mds+18} is steadily growing. Together, these data allow us to measure the orbital motion of pulsar binaries with detectable optical companions from the companion side alone, and to cross-validate it against the radio results. Combined with the
stellar parameters of the companions and the orbital geometry, they further constrain the pulsar mass and the orbital inclination.

The remainder of this paper is organized as follows. Section~\ref{sec:data} describes the data and the sample selection. Section~\ref{sec:results} presents the astrometric fitting method and the orbital solutions.
Section~\ref{sec:discussion} discusses the multi-wavelength properties of the binaries and uses binary timing to constrain the pulsar and companion masses. Section~\ref{sec:summary} summarizes our conclusions.

\section{Data} \label{sec:data}

Version 2.9 of the ATNF pulsar catalogue \citep{mht+05} contains 4503 pulsars. We select those whose positional uncertainty is better than $3^{\prime\prime}$ and which have either an independent parallax distance or orbital information. Sources located in globular clusters are excluded. This yields a sample of 533 pulsars: 100 have both a parallax and an orbital period $P_{\rm b}$, 116 have a parallax only, and 317 have $P_{\rm b}$
only. The search radius for cross-matching with Gaia DR4 is set by the positional uncertainty of each pulsar, with a lower limit of $1^{\prime\prime}$ for sources better than $1^{\prime\prime}$. In the three groups, 31, 4, and 26 pulsars have Gaia DR4 optical sources, respectively. In total, these 61 pulsars are matched to 73 Gaia DR4 optical sources.

We then retrieve the multi-epoch astrometry and radial-velocity (RV) data of these Gaia sources from the Gaia DR4 archive. In the end, only the astrometry is usable for our analysis. 
The Gaia multi-epoch astrometric data include the transit and CCD identifiers, the observation time in Barycentric Coordinate Time (TCB), the along-scan (AL) position and its formal uncertainty, the AL parallax factor at the corresponding epoch, the position angle of the scan direction, and the per-CCD quality flags from the Astrometric Global Iterative Solution (AGIS；\citealt{AGIS+26}).

\section{Results}
\label{sec:results}

\subsection{Astrometric Fitting}

We retain the measurements flagged as \texttt{used\_by\_agis\_al} and fit the
along-scan astrometric displacements by weighted least squares. Following \citet{hpa+23}, the model consists of a five-parameter linear part and a seven-parameter orbital part, giving 12 free parameters:
\begin{equation}
\begin{array}{rl}
\Delta\alpha^*={}&\Delta\alpha^*_0+\mu_{\alpha^*}\Delta t+\varpi\,\Pi_\alpha
 +a_{\rm phot}\big[(u\cos\omega-v\sin\omega)\cos\Omega\\
&-(u\sin\omega+v\cos\omega)\sin\Omega\cos i\big],\\
\Delta\delta={}&\Delta\delta_0+\mu_\delta\Delta t+\varpi\,\Pi_\delta
 +a_{\rm phot}\big[(u\cos\omega-v\sin\omega)\sin\Omega\\
&+(u\sin\omega+v\cos\omega)\cos\Omega\cos i\big],
\end{array}
\end{equation}
where $u=\cos E-e$ and $v=\sqrt{1-e^2}\sin E$. The eccentric anomaly $E$ is defined implicitly by Kepler's equation $E-e\sin E=M$ with mean anomaly $M=2\pi(t-T_{\rm peri})/P$, and $\Pi_\alpha$ and $\Pi_\delta$ are the parallax factors at the corresponding epoch. The free parameters are
$(\Delta\alpha^*_0,\,\Delta\delta_0,\,\varpi,\,\mu_{\alpha^*},\,\mu_\delta;\,P,\,e,\,i,\,\omega,\,\Omega,\,T_{\rm peri},\,a_{\rm phot})$.

The single-star and binary models are compared with
\begin{equation}
\mathrm{BIC}=\chi^2+k\ln N,\qquad
\Delta\mathrm{BIC}=\mathrm{BIC}_{\rm single}-\mathrm{BIC}_{\rm binary},
\end{equation}
where $k$ is the number of free parameters (5 for the single-star model and 12 for the binary model) and $N$ is the number of independent data points, that is, the number of transits after per-transit compression. A value $\Delta\mathrm{BIC}>0$ indicates that the binary orbit model is preferred over
the single-star model.

We fit orbits to 73 Gaia DR4 sources positionally matched to 61 pulsars. Of these, 68 converge, while the remaining 5 have too few usable epochs. Among the converged sources, 9 have $\Delta\mathrm{BIC}>0$ and 6 have $\Delta\mathrm{BIC}>10$. The complete set of astrometric fit parameters is
listed in Table~\ref{tab:tableb1}.

\begin{figure}[!t]
    \centering
    \includegraphics[width=0.99\linewidth]{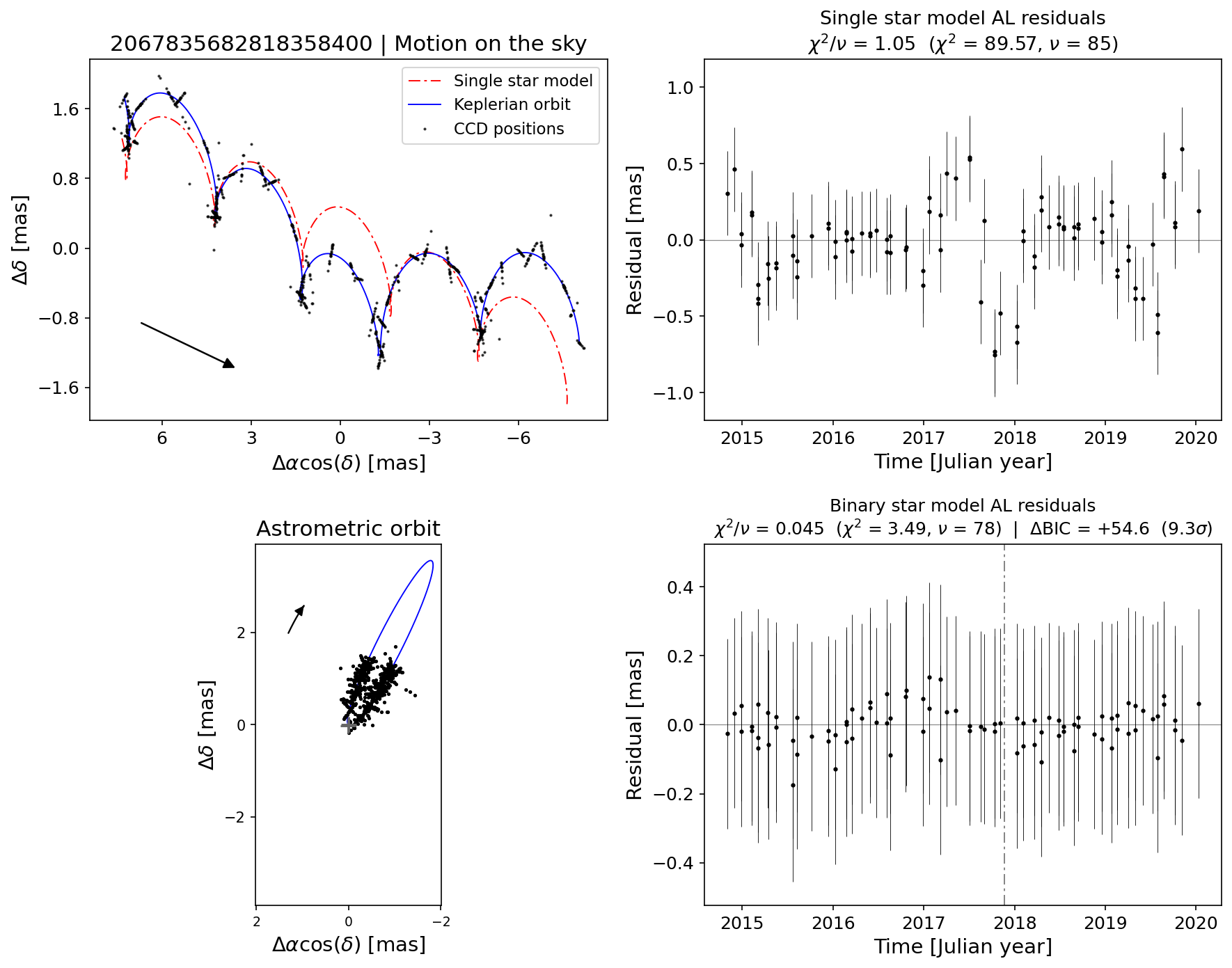}
    \caption{Gaia DR4 along-scan astrometry of the source associated with PSR~J2032$+$4127 (DR4 \texttt{2067835682818358400}).
    \textit{Top left:} motion on the sky. Black points are the transit-averaged along-scan positions, the blue curve is the Keplerian orbit, the red dashed curve the single-star model, and the arrow the direction of time. \textit{Top right:} residuals of the single-star model, which retain the orbital motion. \textit{Bottom left:} the data in the plane of the sky with the full orbit. \textit{Bottom right:} residuals of the Keplerian model, strongly preferred over the single-star solution. Error bars include the common-mode noise of each transit; the vertical dashed line marks periastron.}
    \label{fig:ast}
\end{figure}

Figure~\ref{fig:ast} shows the astrometric orbit solution and the fit residuals for the candidate companion of PSR~J2032$+$4127 (DR4
\texttt{2067835682818358400}). The single-star model can only describe the linear trends of parallax and proper motion and cannot reproduce the periodic
excursion of about 1.5~mas, so its residuals retain a systematic structure that varies with orbital phase. The 12-parameter Keplerian solution removes this structure entirely: the reduced $\chi^2/\nu$ drops to 0.045 and $\Delta\mathrm{BIC}=+54.6$ (about $9.3\sigma$), indicating that the data support the binary model. The fitting results for all 73 Gaia DR4 sources are presented in Table \ref{tab:tableb1}.

\begin{figure}
    \centering
    \includegraphics[width=0.9\linewidth]{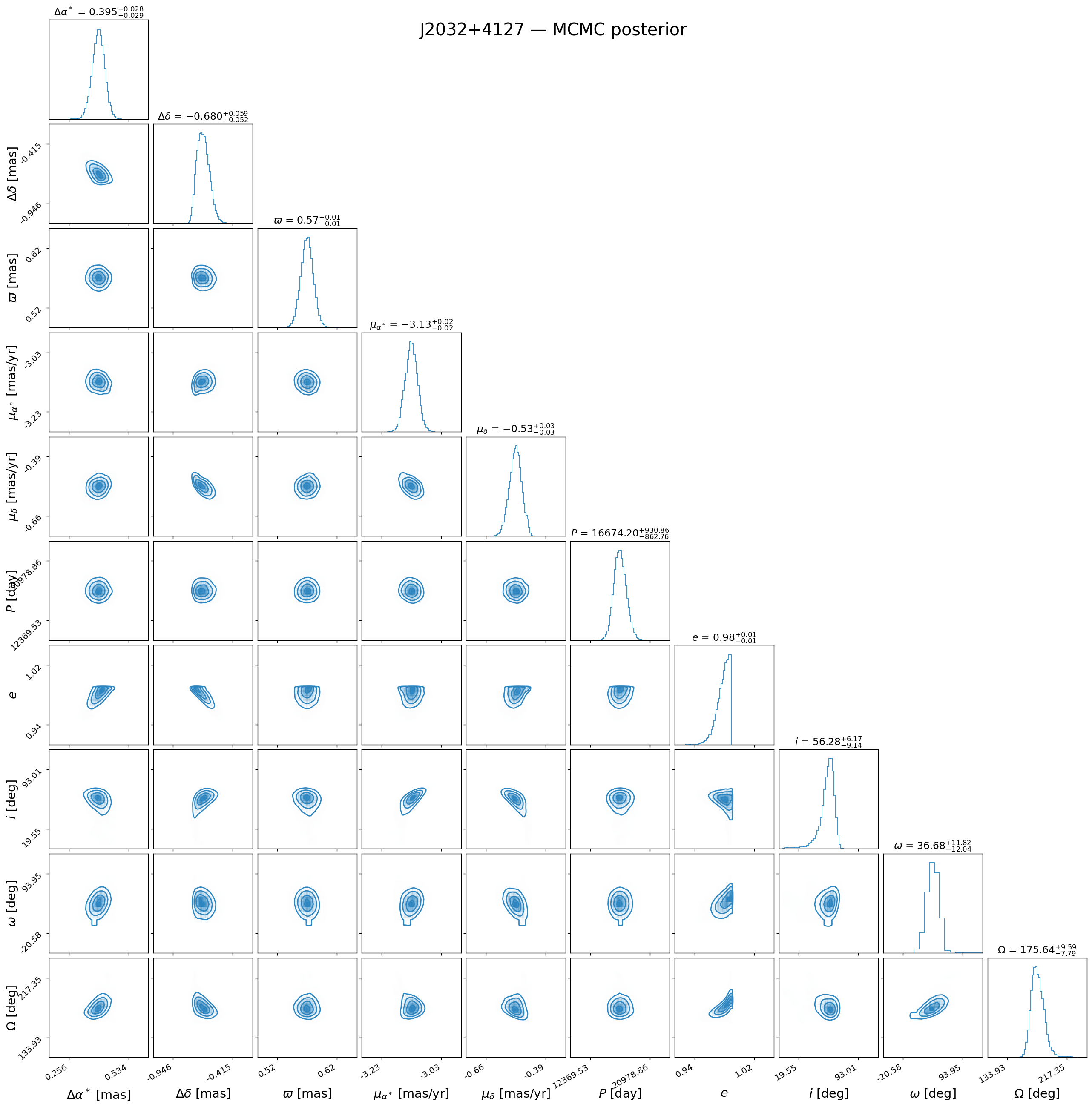}
    \caption{Posterior distributions from the MCMC fit of
    PSR~J2032$+$4127 (DR4 \texttt{2067835682818358400}). The angles $\omega$ and $\Omega$ are degenerate under a $180^\circ$ rotation: both branches describe the same orbit, and only the branch with the
    lower $\chi^2$ is shown.}
    \label{fig:corner}
\end{figure}

\begin{sidewaystable}
    \centering
    \setlength{\tabcolsep}{2pt}
    \caption{Radio parameters and Gaia DR4 astrometric solutions. }
    \begin{tabular}{lccccccccccc}
      \hline
      \hline
      \multirow{2}{*}{Pulsar} & \multicolumn{5}{c}{Radio (ATNF v2.9)} &
      \multirow{2}{*}{DR4 identifier} & \multicolumn{5}{c}{Gaia DR4 orbit fit} \\
      \cline{2-6} \cline{8-12}
       & RAJ & DEJ & $P_{\rm b}$ & $\sigma_{P_{\rm b}}$ & $\varpi$ & &
       $\varpi_{\rm fit}$ & $P_{\rm fit}$ & $e_{\rm fit}$ & $i_{\rm fit}$ &
       $\Delta$BIC \\
       & (J2000 deg) & (J2000 deg) & (d) & (d) & (mas) & & (mas) & (d) & &
       (deg) & \\
      (1) & (2) & (3) & (4) & (5) & (6) & (7) & (8) & (9) & (10) & (11) &
      (12) \\
      \hline
J2032+4127 & 308.05466 & 41.45675 & 16800.000 & 900.000 & 0.690 $\pm$ 0.040 & 2067835682818358400 & 0.564 $\pm$ 0.055 & 15902.48 $\pm$ 105501.78 & 0.990 $\pm$ 0.181 & 126.6 $\pm$ 99.0 & 54.6 \\
J2108+4516 & 317.09726 & 45.27360 & 269.435 & 5.0e-06 & 0.306 $\pm$ 0.014 & 2162555482829978496 & 0.279 $\pm$ 0.013 & 266.04 $\pm$ 2.20 & 0.720 $\pm$ 0.457 & 112.5 $\pm$ 15.1 & 11.7 \\
J0534+2200 & 83.63306 & 22.01450 & \nodata & \nodata & 0.530 $\pm$ 0.060 & 3403818172572314624 & 0.419 $\pm$ 0.105 & 90.45 $\pm$ 0.55 & 0.307 $\pm$ 0.371 & 76.8 $\pm$ 10.2 & 14.4 \\
J1456-6843 & 223.99968 & -68.72764 & \nodata & \nodata & 2.200 $\pm$ 0.300 & 5800163843613786496 & 0.184 $\pm$ 0.059 & 95.12 $\pm$ 0.45 & 0.505 $\pm$ 0.333 & 93.9 $\pm$ 5.3 & 8.0 \\
      \hline
    \end{tabular}
    \begin{flushleft}\noindent\textbf{Notes.} 
    Column (1): pulsar name.
    Columns (2)--(3): right ascension and declination ( J2000, deg).
    Columns (4)--(5): radio orbital period and its uncertainty.
    Column (6): ATNF trigonometric parallax. Column (7): Gaia DR4 source identifier.
    Columns (8)--(11): parallax, orbital period, eccentricity and inclination from the 12-parameter astrometric fit, each followed by its
    formal uncertainty; 
    column (12) gives
    $\Delta\mathrm{BIC}=\mathrm{BIC}_{\rm single}-\mathrm{BIC}_{\rm binary}$.
    Only sources with $\Delta\mathrm{BIC}>0$ and with either no radio period or an astrometric period within 25\% of $P_b$ are listed.
    Most of the remaining counterparts have astrometric solutions that do not reproduce the radio period. The catalog parallaxes of J2032$+$4127 and J2108$+$4516 are taken from Gaia DR2 \citep{jkc+18}. The complete table, which also gives the formal position uncertainties, is published in machine-readable form.
    \end{flushleft}
    \label{tab:tableb1}
\end{sidewaystable}

\subsection{Three Highest-Priority Pulsar Companion Stars}

Among the 73 Gaia DR4 stars, the astrometric periods generally do not match the radio orbital periods $P_{\rm b}$. Of the 64 sources that have both a radio $P_{\rm b}$ and an astrometric period, only 4 have a period ratio within 25\%. For the remaining systems, the ratio is typically at least two. Such mismatched solutions are usually poorly sampled. Even when $\Delta\mathrm{BIC}>0$, inspection shows that the orbital parameters are unreliable. The sources whose periods do agree are currently concentrated at long periods. 

Short-period binaries, by contrast, remain difficult to identify. This may be related to the Gaia time sampling and scanning strategy, and to the complexity of short-period orbital signals in the astrometric solution. The situation is expected to improve as more epochs accumulate, in particular with the additional data from Gaia DR5.

One of the period-consistent sources is J1748-3009 (DR4 \texttt{4056051669987999360}). Its astrometric period agrees with the radio value, but its counterpart is a faint object with $G=20.7$. Its fitted parallax of $29.1\pm23.9$~mas is completely unconstrained, and the signal-to-noise ratio of its astrometric amplitude is only 0.14. It also has $\Delta\mathrm{BIC}=-5.8$. We therefore regard both its parallax and its orbit as unreliable, and exclude it from the analysis.

We thus restrict the sample to three sources. Their periods agree with the radio values, and their signal-to-noise ratios are relatively high: PSR~J2032$+$4127, PSR~J2108$+$4516, and PSR~J1302$-$6350. For all three, the astrometric and radio periods differ by less than 5\%.

PSR~J1302-6350 has an independent VLBI trigonometric parallax of $0.38\pm0.05$~mas \citep{mds+18}, consistent with the astrometric parallax. The radio and optical astrometric orbits of PSR~J1302-6350 (also known as PSR B1259-63) were jointly analysed in detail in our previous paper \citep{li+26}, and we therefore do not repeat that analysis here. The catalogue parallaxes of PSR~J2032+4127 and PSR~J2108+4516 are taken from Gaia DR2 \citep{jkc+18}. 

The fit uncertainties of the remaining two sources are large. We therefore adopt the least-squares solutions above as starting points and sample the same 12-parameter model space with MCMC, using the emcee package \citep{flg13}. The first 3000 steps are discarded as burn-in. For the sampling strategy, the orbital period of PSR~J2108+4516 is kept free. The period of PSR~J2032+4127 is instead constrained by a Gaussian prior centred on the ATNF radio period. This suppresses the long tail of long-period solutions. Figure~\ref{fig:corner} shows the posterior distributions obtained for the optical companion of PSR~J2032+4127. The posterior medians and the 16-84 percentile intervals of the parameters of the two optical companions are summarized in Table~\ref{tab:three}.

\begin{deluxetable*}{lcc}
\tabletypesize{\footnotesize}
\tablecaption{MCMC orbital solutions for J2032$+$4127 and J2108$+$4516
\label{tab:three}}
\tablehead{
\colhead{Parameter} & \colhead{J2032$+$4127} & \colhead{J2108$+$4516}
}
\startdata
$\Delta\alpha^*$ [mas] & $0.395^{+0.028}_{-0.029}$ & $0.002\pm{0.009}$ \\
$\Delta\delta$ [mas] & $-0.680^{+0.059}_{-0.052}$ & $0.006\pm{0.009}$ \\
$\varpi$ [mas] & $0.570\pm{0.010}$ & $0.282\pm{0.011}$ \\
$\mu_{\alpha^*}$ [mas\,yr$^{-1}$] & $-3.127\pm{0.020}$ & $-4.286\pm{0.005}$ \\
$\mu_{\delta}$ [mas\,yr$^{-1}$] & $-0.525^{+0.028}_{-0.030}$ & $-4.829\pm{0.006}$ \\
$P$ [d] & $16674^{+931}_{-863}$ & $267.5\pm{2.5}$ \\
$e$ & $0.980^{+0.007}_{-0.011}$ & $0.087$ (fixed) \\
$i$ [deg] & $56.3^{+6.2}_{-9.1}$ & $61.5^{+12.1}_{-20.8}$ \\
$\omega$ [deg] & $36.7^{+11.8}_{-12.0}$ & $194.7^{+90.9}_{-45.6}$ \\
$\Omega$ [deg] & $175.6^{+9.6}_{-7.8}$ & $258.2\pm{12.8}$ \\
$a_{\rm phot}$ [mas] & $2.296^{+0.262}_{-0.173}$ & $0.081\pm{0.013}$ \\
$\chi^2/\nu$ & $1.02^{+0.07}_{-0.05}$ & $1.13^{+0.07}_{-0.05}$ \\
\enddata
\tablecomments{$\Delta\alpha^*$ and $\Delta\delta$ are the position offsets at
the reference epoch J2017.5. The eccentricity of J2032$+$4127 was sampled from
a Gaussian prior of $0.960\pm0.030$ from radio timing; for J2108$+$4516 it was
held fixed at the radio value. $\chi^2/\nu$ is evaluated at the posterior
samples with $\nu=N_{\rm transit}-12=78$ and $82$ for the two sources; the
inclination is folded to $0-90^\circ$.}
\end{deluxetable*}

\section{Discussion}
\label{sec:discussion}

\subsection{Companion Stars and Multi-wavelength Observations}

Both systems are young, non-recycled pulsars with massive emission-line companions, whose nature has been confirmed through multi-wavelength observations. Binaries of this type with such long orbital periods are rare, with only six confirmed systems compiled in the compilation of \citet{v24}.

The companion of PSR~J2108$+$4516 has been identified as the OBe star EM$^*$~UHA~138 ($V\simeq11$) through sub-arcsecond VLA imaging. The pulsar is eclipsed by the companion over most orbital phases, with strong orbital-phase variations in its dispersion measure and scattering time-scale, indicating a dense circumstellar disc or a thick stellar wind around the companion \citep{afm+23}. The companion mass inferred from the optical observations ($17.5$--$23\,M_\odot$) corresponds to an orbital inclination of $50.3^\circ$--$58.3^\circ$, broadly consistent with our astrometric constraint of $i=61.5^\circ$ ($40.7^\circ$--$73.6^\circ$).

The optical companion of PSR~J2032$+$4127 is the Be star MT91~213. The two positions agree to better than $0.4^{\prime\prime}$, and both belong to the Cyg~OB2 association at a distance of $1.4$--$1.7$~kpc \citep{lsk+15}.
Subsequent multi-wavelength observations established an orbital period of several decades and fixed the time of the 2017 periastron passage \citep{hnl+17}.

In X-rays, PSR~J2032$+$4127 has been monitored over many years with Swift, XMM-Newton, and NuSTAR. As the pulsar approaches periastron, its X-ray luminosity rises by about an order of magnitude, accompanied by flares on week-to-month time-scales \citep{hnl+17,lkt+17}. This X-ray emission is not
powered by accretion onto the compact object. It arises instead from synchrotron radiation and inverse Compton scattering in the shock where the relativistic pulsar wind collides with the outflow of the massive star \citep{utt+09,hnl+17}.
This mechanism differs fundamentally from the accretion-dominated emission of classical Be/X-ray binaries. No X-ray monitoring has yet been reported for PSR~J2108$+$4516.

In $\gamma$-rays, PSR~J2032$+$4127 has been detected unambiguously. The system belongs to the class of $\gamma$-ray binaries that consist of a young pulsar and a massive emission-line star. During the 2017 periastron passage, VERITAS and
MAGIC detected point-like TeV emission whose flux varied by more than an order of magnitude. This provided compelling evidence for its association with the pulsar-Be star system \citep{abb+18}, establishing it as the second TeV binary with a confirmed compact-object identification. It is also the first $\gamma$-ray binary in which pulsations have been detected in $\gamma$-rays \citep{lwl+26}. By contrast, no $\gamma$-ray detection has been reported for PSR~J2108$+$4516.

Statistics from the ATNF pulsar catalogue show that both pulsar binaries studied here lie in the extreme long-period tail of the known distribution of pulsar binaries. Among the 4503 pulsars in the catalogue, PSR~J2108$+$4516 and PSR~J2032$+$4127 rank 25th and 2nd in orbital period, corresponding to the top
4.2\% and 0.3\% of the distribution. The cumulative distribution shows that binaries with $P_{\rm b}$ above 269~d and 16800~d account for only 0.5\% and 0.02\% of the full sample. In particular, the $\sim$46~yr orbit of PSR~J2032$+$4127 is the second longest known among pulsar binaries, after
PSR~J0210$+$5845 ($46.5$~yr), whose optical companion is a B6V main-sequence star \citep{v24}.

Overall, multi-wavelength observations have established the nature of these two rare pulsar binaries. Further constraints on their orbital properties and masses are also essential for understanding the dynamics and evolutionary history of these systems. In the following, we use astrometric and pulsar-timing information to investigate their fundamental masses.

\subsection{Mass Constraints from Timing and Astrometry}
\begin{figure}
    \centering
    \includegraphics[width=0.8\linewidth]{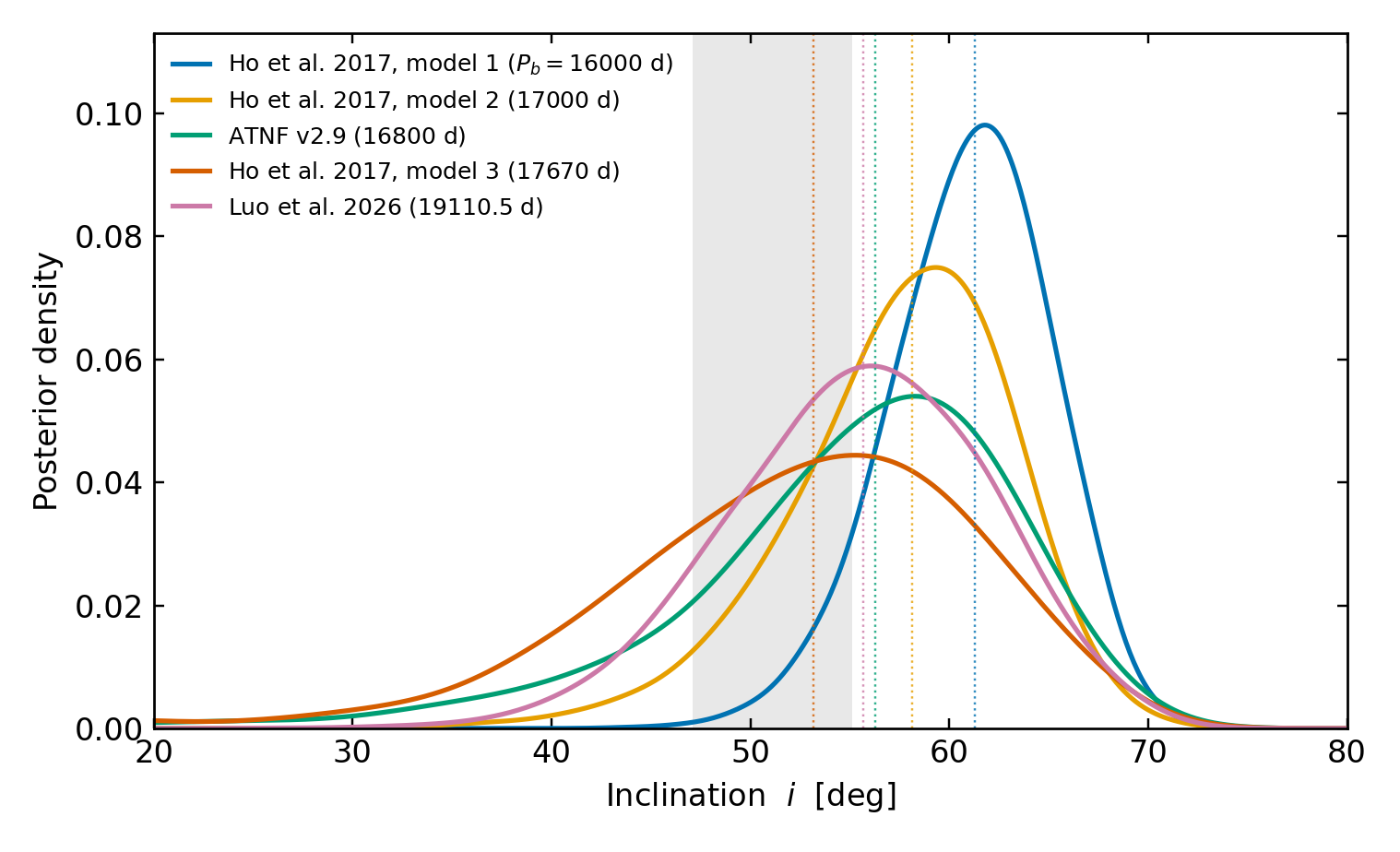}
    \caption{Posterior distributions of the astrometric inclination of PSR~J2032$+$4127 obtained when the $P_b$ and $e$ of each published timing solution are used as priors. Dotted lines mark the medians, and the grey band shows the range $i=47.1^\circ$--$55.1^\circ$ that \citet{lwl+26} derive from the radio mass function together with the mass of the Be star.
    Because $P_b$ and $i$ are coupled through the astrometric amplitude, the inclination moves from $61.3^\circ$ to $53.2^\circ$ as $P_b$ increases from 16000 to 17670~d, but all five solutions agree within about $1\sigma$.}
    \label{fig:inc}
\end{figure}

Both pulsar binaries also have a history of timing observations, in radio or in $\gamma$-rays, from which their mass functions can be derived through the projected semi-major axis. $A_1\equiv x=a_1\sin i/c$ is the projected semi-major axis of the pulsar orbit relative to the system barycentre, in light-seconds, and is measured from the orbital modulation of the pulse arrival
times (TOAs). The mass function $f_p(M)=4\pi^2(A_1c)^3/(GP_b^2)$ depends on the cube of $A_1$, so the accuracy of $A_1$ directly sets the accuracy of the companion mass. The two sources differ greatly in how well $A_1$ is determined.

Once the timing mass function is known, we can apply the two-mass-function solution. The radio (or $\gamma$-ray) mass function $f_p$ is combined with the Gaia astrometric mass function $f_g(M)=4\pi^2(a_{\rm phot}\sin i/\varpi)^3/(GP_b^2)$. This yields $M_p$, $M_c$, and their ratio $q=M_c/M_p=(f_p(M)/f_g(M))^{1/3}$ simultaneously, without assuming any mass.

The binary nature of PSR~J2108$+$4516 was established only recently, when the pulsar was timed with CHIME \citep{afm+23}. Their table 2 gives the projected semi-major axes of two timing models, $A_1=856.26465(4)$ and $856.26208(5)$~lt-s. The two values differ by $2.57\times10^{-3}$~lt-s, about 40 times the formal uncertainty. The difference arises mainly from whether a second derivative of the spin frequency is included to describe the timing noise. Including it reduces the RMS of the timing residuals from $2152\,\mu$s to $406\,\mu$s. The orbital periods of the two models also differ slightly, and the effect of this difference on the mass function nearly cancels that of the change
in $A_1$. The impact on the binary mass constraint is therefore negligible. We also calculated the mass functions of both models and obtained $f(M)=9.285276(1)$ and $9.285276(2)\,M_\odot$. The two differ by only $7.6\times10^{-7}\,M_\odot$.

The mass function of PSR~J2108$+$4516 is therefore precise, $f(M)=9.285276(2)\,M_\odot$. Combined with the astrometry, it gives $i=61.5^\circ$ ($40.7^\circ$--$73.6^\circ$), which corresponds to
$M_p\simeq2.53\,M_\odot$ and $M_c\simeq16.1\,M_\odot$. The pulsar mass tends to be high, close to or even above the heaviest neutron stars known ($\sim$ $2.0$--$2.4\,M_\odot$). The companion mass agrees with the optical estimate for the OBe star ($17.5$--$23\,M_\odot$; \citealp{afm+23}) and with the Gaia DR4
GSP-Phot value ($22.8\,M_\odot$; \citealp{cab+26}). The $3\sigma$ lower bound is still $1.5\,M_\odot$, however, so a normal neutron star mass cannot be excluded.

The value of $A_1$ for PSR~J2032$+$4127 is the least certain. \citet{lsk+15} reported two solutions when establishing the binary nature of the source, $A_1=8819\pm1250$ and $11151\pm1250$~lt-s. \citet{hnl+17} refitted the TOAs with
three representative orbital periods (16000, 17000, and 17670~d) and obtained $A_1=7138(48)$, $9022(216)$, and $16335(3737)$~lt-s, corresponding to mass functions of $1.5$, $2.7$, and $15.0\,M_\odot$. ATNF v2.9 adopts $P_b=16800\pm900$~d and $A_1=14000\pm7000$~lt-s for this source, citing
\citet{hnl+17}. These values are intermediate between the published models ($A_1$ equals none of them) and correspond to $f(M)\simeq10.4\,M_\odot$, the value used earlier in this paper. Overall, $f(M)$ for this source varies between $1.5$ and
$15\,M_\odot$, a range of an order of magnitude.

Recently, \citet{lwl+26} updated the orbital parameters of the system using about 16 years of Fermi-LAT pulse arrival times, which cover roughly 8 years before and after periastron. Their Table 1 gives $P_{\rm orb}=19110.5\pm2.1$~d
(about 52.3~yr), $A_1=a_1\sin i=12613.3(9)$~lt-s, $e=0.979889(2)$, and $\omega=29.968^\circ$, with a precision two orders of magnitude better than earlier determinations. The corresponding mass function is $f(M)=5.9\,M_\odot$.
From this mass function and the mass of the Be star, they derive
$i\simeq47.1^\circ$--$55.1^\circ$, consistent with the astrometric inclination measured here, $56.3^\circ$ ($47.2^\circ$--$62.5^\circ$). Assuming a neutron star mass of $M_1=1.4\,M_\odot$, the mass function implies a companion mass of $M_c\simeq13$--$18\,M_\odot$, consistent with the expected mass range of a typical Be star. This suggests that the order-of-magnitude spread among earlier values mainly reflects the long-standing failure of the orbital period to converge.

To test how the inclination depends on the period prior, we repeated the 12-parameter fit and the MCMC sampling for the Gaia DR4 data of PSR~J2032$+$4127, changing only the $(P_b,\,e)$ prior. We adopted the three models of \citet{hnl+17}, the ATNF v2.9 catalogue value, and the Fermi-LAT solution of \citet{lwl+26}, while the other 10 parameters remained constrained by the astrometry alone. Since the representative models quote no formal uncertainties, we used a period prior width of $\pm900$~d; for the \citet{lwl+26} solution we used $\pm50$~d.

Figure~\ref{fig:inc} shows that, with the baseline currently available, different $P_b$ priors shift the inclination systematically. As $P_b$ increases from 16000 to 17670~d, the median $i$ decreases monotonically from $61.3^\circ$ to
$53.2^\circ$. This trend follows directly from the astrometric mass function $f_g=4\pi^2(a_{\rm phot}\sin i)^3/(GP_b^2)$. The amplitude $a_{\rm phot}$ is tightly constrained by the data. At fixed $f_g$, a longer period therefore requires a smaller $\sin i$ to produce the same angular amplitude, and hence a smaller inclination.

The $1\sigma$ intervals of the five solutions are $8^\circ$--$18^\circ$, much larger than the $\sim8^\circ$ spread among their medians. The five solutions are therefore statistically compatible, and all of them overlap the range
$i\simeq47.1^\circ$--$55.1^\circ$ derived by \citet{lwl+26} from the mass function and the Be star mass. The astrometric inclination thus depends only weakly on the $P_b$ prior. The parameter that has not yet converged is the orbital period itself.

The mass estimates, however, are more sensitive to the orbital period than to the inclination. As introduced in the opening paragraphs of this section, the pulsar-timing mass function \(f_{\rm p}\), together with the Gaia astrometric mass function \(f_{\rm g}\), provides two independent constraints:
\[
f_{\rm p} (M)=\frac{(M_{\rm c}\sin i)^3}{(M_{\rm p}+M_{\rm c})^2},
\qquad
f_{\rm g} (M)=\frac{(M_{\rm p}\sin i)^3}{(M_{\rm p}+M_{\rm c})^2}.
\]
We therefore solve these two mass-function equations simultaneously to derive the pulsar mass \(M_{\rm p}\) and companion mass \(M_{\rm c}\). A change in \(P_{\rm b}\) alters \(f_{\rm p}\) directly. It also affects the inferred inclination \(i\), and the two effects act in the same direction.

Table~\ref{tab:3} summarizes the masses obtained by combining each of the five timing solutions with the astrometry. From model 1 to model 3 of \citet{hnl+17}, $M_c$ increases monotonically from $3.4$ to $27.4\,M_\odot$, and $M_p$ from $0.8$
to $2.9\,M_\odot$. Among the five solutions, only the longer $\gamma$-ray timing solution of \citet{lwl+26} yields a plausible neutron star mass together with a
Be star companion mass ($M_p\simeq2.0\,M_\odot$, $M_c\simeq13.6\,M_\odot$). In this case, 98\% of the posterior samples lie within $0.7\le M_p\le3\,M_\odot$. Model 3, in contrast, requires $M_p\simeq2.9\,M_\odot$, close to the heaviest neutron stars observed, with almost no samples inside the physical range. An $8^\circ$ change in the prior thus translates into nearly an order of magnitude in mass. The final convergence of the period is therefore not merely a kinematic issue: it directly determines how reliable the companion masses of these systems are. The Gaia DR4 GSP-Phot mass of the companion of PSR~J2032$+$4127 \citep{cab+26}, $10.2\,M_\odot$, agrees within $1\sigma$ with our value of $13.6\,M_\odot$.

\begin{deluxetable*}{llccccccc}
\tabletypesize{\scriptsize}
\setlength{\tabcolsep}{4pt}
\tablecaption{Radio timing solutions and the implied companion masses}
\label{tab:3}
\tablehead{
\colhead{Pulsar} & \colhead{Timing solution} & \colhead{$A_1$ [lt-s]} &
\colhead{$P_b$ [d]} & \colhead{$f(M)$ [$M_\odot$]} &
\colhead{$i$ [deg]} & \colhead{$M_p$ [$M_\odot$]} &
\colhead{$M_c$ [$M_\odot$]} & \colhead{Gaia $M_c$ [$M_\odot$]}}
\startdata
J2108$+$4516 & \cite{afm+23}, model 1 & $856.26465(4)$ & $269.436227(3)$ & $9.285276(1)$ & $61.5^{+12.1}_{-20.8}$ & $2.53^{+0.30}_{-0.37}$ [$1.5$--$3.0$] & $16.1^{+3.9}_{-2.1}$ [$12.3$--$38.1$] & \nodata \\
J2108$+$4516 & \cite{afm+23}, model 2 & $856.26208(5)$ & $269.435003(5)$ & $9.285276(2)$ & $61.5^{+12.1}_{-20.8}$ & $2.53^{+0.30}_{-0.37}$ [$1.5$--$3.0$] & $16.1^{+3.9}_{-2.1}$ [$12.3$--$38.1$] & $22.78^{+1.10}_{-0.38}$ \\
J2032$+$4127 & \cite{hnl+17}, model 1 & $7138(48)$ & $16000$ & $1.53(3)$ & $61.3^{+3.7}_{-4.3}$ & $0.77^{+0.07}_{-0.05}$ [$0.7$--$1.1$] & $3.4^{+0.4}_{-0.3}$ [$2.9$--$5.5$] & \nodata \\
J2032$+$4127 & \cite{hnl+17}, model 2 & $9022(216)$ & $17000$ & $2.73(20)$ & $58.1^{+4.7}_{-6.0}$ & $1.18^{+0.17}_{-0.12}$ [$0.9$--$2.2$] & $6.3^{+1.3}_{-0.7}$ [$4.8$--$17.9$] & \nodata \\
J2032$+$4127 & ATNF v2.9 & $14000(7000)$ & $16800(900)$ & $10.4(15.7)$ & $56.3^{+6.2}_{-9.1}$ & $2.63^{+0.24}_{-0.27}$ [$2.0$--$3.0$] & $21.2^{+3.6}_{-2.4}$ [$16.3$--$33.1$] & \nodata \\
J2032$+$4127 & \cite{hnl+17}, model 3 & $16335(3737)$ & $17670$ & $15.0(10.3)$ & $53.2^{+7.8}_{-9.8}$ & $2.93^{+0.05}_{-0.11}$ [$2.6$--$3.0$] & $27.4^{+2.7}_{-1.7}$ [$22.7$--$34.9$] & \nodata \\
J2032$+$4127 & \cite{lwl+26}, $\gamma$-ray & $12613.3(9)$ & $19110.5(21)$ & $5.900(2)$ & $55.9^{+6.5}_{-7.0}$ & $1.99^{+0.21}_{-0.16}$ [$0.9$--$2.9$] & $13.6^{+3.8}_{-2.1}$ [$9.9$--$30.5$] & $10.17^{+0.30}_{-0.24}$ \\
\enddata
\tablecomments{Every row uses the MCMC fit obtained with the $P_b$ and $e$ of that same timing solution as priors. Uncertainties on $A_1$ and $P_b$ are those of the original references and are given in parentheses on the last
digits; the $f(M)$ uncertainty follows from these, and is below
$10^{-4}\,M_\odot$ for J2108$+$4516. The masses are obtained from the two-mass-function solution described in Section 4.2. Values are posterior medians with the 16th/84th percentiles
as upper/lower $1\sigma$ uncertainties; the $3\sigma$ range follows in brackets. The last column gives the stellar mass from the GSP-Phot solution of Gaia DR4 \citep{cab+26} for the companion.}
\end{deluxetable*}

\section{Summary}
\label{sec:summary}
Pulsar binaries with massive OBe/Be companions are extremely rare and provide valuable laboratories for studying compact-object interactions with massive stars and their circumstellar environments. Their orbital properties and component masses, however, remain challenging to constrain, particularly for systems with very long orbital periods. Here, we use Gaia DR4 multi-epoch astrometry, together with pulsar-timing measurements, to investigate the orbital properties and masses of two such systems. Our main conclusions are as follows.

\begin{enumerate}

\item From the ATNF pulsar catalogue we selected 533 pulsars with accurate positions and with either a parallax or orbital information. 
Cross-matching them with Gaia DR4 yielded 73 optical counterparts for 61 pulsars, to each of which
we fitted a 12-parameter Keplerian orbit by least squares. Three sources show the most significant orbital signals: PSR~J2032$+$4127, PSR~J2108$+$4516, and PSR~J1302$-$6350, with $\Delta\mathrm{BIC}=+54.6$, $+11.7$, and $+30.8$, respectively.
PSR~J1302$-$6350 has already been analysed in our previous work. 

\item Focusing on the long-period massive-star–pulsar systems PSR~J2032$+$4127 and PSR~J2108$+$4516, we used MCMC to obtain full posterior distributions of the companion orbital parameters, and measure inclinations of $55.9^{+6.5}_{-7.0}\,^\circ$ and $61.5^{+12.1}_{-20.8}\,^\circ$,
respectively. These values agree with previous observations within $1\sigma$.

\item Their companions are the Be star MT91~213 and the OBe star
EM$^*$~UHA~138, respectively. PSR~J2032$+$4127 shows both X-ray emission and a confirmed $\gamma$-ray binary nature, whereas PSR~J2108$+$4516 so far has only radio and optical observations. Both orbital periods lie at the long-period end of the known distribution of pulsar binaries.

\item Using the projected semi-major axes measured by radio and $\gamma$-ray timing, the two-mass-function method provides independent mass constraints of
$M_p/M_{\rm c}\simeq2.0/13.6\,M_\odot$ for PSR~J2032$+$4127 and
$2.5/16.1\,M_\odot$ for PSR~J2108$+$4516. The case of PSR~J2032$+$4127 is particularly instructive: because its period is so long, earlier radio orbital models conflict with the mass ranges expected for a neutron star and for a Be star. Our astrometric results support the latest Fermi-LAT timing measurement.

\end{enumerate}

We have shown that Gaia optical astrometry can independently track the orbital
motion of visible massive companions in known pulsar binaries, and that it
provides dynamical mass constraints when combined with timing. The positional
signal-to-noise ratio of Gaia DR4 for hot, heavily reddened stars is still
limited, and systems with periods of decades will require longer baselines. In
addition, the sources whose periods currently agree are concentrated at long
periods, while short-period binaries remain difficult to identify. This may be
related to the Gaia time sampling and scanning strategy, and to the complexity
of short-period orbital signals in the astrometric solution. The situation
should improve as the observing baseline is extended.

\section*{Acknowledgments}
This work was funded by the National Key R\&D Program of China (grant No.2024YFA1611504); the NSFC Grands
Nos. 12503071, 12403077, and 12403041; the Xinjiang Talent Development Fund (No. XJRC-2025-KJ-YJ-CXPT-180); and the Key Laboratory for Radio Astronomy.

This work has made use of data from the European Space Agency (ESA) mission Gaia (www.cosmos.esa.int/gaia), processed by the Gaia Data Processing and Analysis Consortium (DPAC, www.cosmos.esa.int/web/gaia/dpac/consortium).

\bibliography{sample631}{}
\bibliographystyle{aasjournal}


\end{CJK*}
\end{document}